\pdfoutput=1
\documentclass[11pt]{article}

\usepackage[preprint]{acl}

\usepackage{listings}
\usepackage{times}
\usepackage{latexsym}
\usepackage[T1]{fontenc}
\usepackage[utf8]{inputenc}
\usepackage{microtype}
\usepackage{inconsolata}
\usepackage{graphicx}
\usepackage{booktabs}
\usepackage{multirow}
\usepackage{array}
\usepackage{colortbl}
\usepackage{makecell}
\usepackage{xcolor}
\usepackage{amsmath,bm}
\usepackage{amssymb}
\usepackage{amsfonts}
\usepackage{kotex}
\usepackage[hang,flushmargin]{footmisc} 
\usepackage[most]{tcolorbox}
\usepackage{subcaption}
\usepackage{algorithm}
\usepackage{algorithmic}
\usepackage{placeins}

\usepackage{float}
\usepackage[most]{tcolorbox}
\newtcolorbox{promptbox}[1][]{
  colback=gray!5,
  colframe=gray!40,
  boxrule=0.5pt,
  arc=2mm,
  left=1em, right=1em, top=1em, bottom=1em,
  fontupper=\small\ttfamily,
  title=\textbf{#1}
}

\title{RAPID: Relaxed Acceptance for KL-Bounded Speculative Decoding\\
with Target-Trajectory Distillation in Text-to-Speech}

\author{Seungbeom Kim, Junwon Moon, Hoseong Ahn, Yoonji Park, Kyuhong Shim \\
Sungkyunkwan University, Korea \\
{ \texttt{\{sbkim2345, khshim\}@skku.edu}}
}

\begin{document}
\maketitle

\begin{abstract}
Speculative decoding (SD) accelerates autoregressive inference by verifying multiple tokens proposed by a lightweight draft model, but strict verification yields low acceptance rates in LLM-based text-to-speech (TTS), limiting the achievable speedup.
Existing SD relaxation methods increase draft-token acceptance but may cause the output distribution to deviate substantially from the target distribution, degrading generation quality.
We propose RAPID, which formulates relaxed SD as a KL-constrained acceptance-maximization problem and derives the optimal acceptance criterion within a KL divergence budget.
We further train the draft model through distillation on target-generated trajectories to align the model under inference-time contexts.
Experiments show that RAPID achieves up to 1.96$\times$ speedup over target-only inference and a better speed-quality trade-off than prior relaxation methods.
We release our code for the research community.\footnote{\label{fn:code}\url{https://github.com/slpr-lab/RAPID}}
\end{abstract}

\section{Introduction}\label{sec:intro}

Large language model (LLM)-based text-to-speech (TTS) systems have achieved high naturalness and expressiveness~\cite{wang2023neural, ye2025llasa, hu2026qwen3}, but autoregressive speech-token generation remains a major bottleneck to low-latency inference~\cite{li2025fast, nguyen2025accelerating}.
Speculative decoding (SD) accelerates autoregressive generation by using a lightweight draft model to propose multiple tokens that are verified in parallel by the target model~\cite{leviathan2023fast}, while preserving the target model's output distribution under strict verification.
However, applying SD to TTS remains challenging because speech generation is inherently one-to-many; multiple speech token sequences can represent plausible realizations of the same linguistic content~\cite{liu2025analyzing,yanuka2026principled}.
This ambiguity can increase token-level disagreement between the draft and target models, causing strict verification to reject plausible draft continuations and limiting the achievable speedup.

Several methods have relaxed SD's strict acceptance criterion to increase draft token acceptance, using heuristic adjustments~\cite{lin2025accelerating} or coarse-grained speech token groups~\cite{yanuka2026principled}.
Although such relaxation can improve inference speed, accepting tokens beyond the strict rejection-sampling rule generally shifts the induced output distribution from the target distribution, potentially degrading generation quality~\cite{hao2026cactus}.
The challenge is therefore to increase the token acceptance rate while explicitly constraining the distribution shift induced by relaxation.

To address this problem, we propose \textbf{R}elaxed \textbf{A}cceptance for KL-bounded s\textbf{P}eculat\textbf{I}ve \textbf{D}ecoding (RAPID), which formulates relaxed SD as an acceptance-maximization problem under an explicit per-step KL-divergence constraint.
RAPID directly bounds the divergence between the relaxed output distribution and the target distribution, and derives the optimal acceptance criterion within this per-step budget.
Our approach is different from Cactus~\citep{hao2026cactus}, whose budget constrains a proposal-specific auxiliary distribution instead of actual divergence.
In addition, we train the draft model via KL-based distillation on target-generated trajectories produced using the same sampling configuration as inference.
Together, these components establish a unified speculative decoding framework: distillation aligns the draft distribution with target under actual inference contexts, while RAPID constrains the divergence during generation.

Experimental results show that RAPID consistently provides a better speed-quality trade-off than existing methods.
Target-trajectory distillation further improves both strict and relaxed SD, achieving up to 1.96$\times$ speedup and the lowest WER among competing methods.
To our knowledge, this is the first work to introduce an explicit KL bound on the output distribution of relaxed SD and to combine it with target-trajectory distillation for TTS.
\section{RAPID: Relaxed Acceptance for KL-bounded Speculative Decoding}\label{sec:method}

\subsection{Problem Formulation}
\label{sec:final-kl-method}

Let $\mathcal V$ denote the speech-token vocabulary and
$\mathcal S_{\mathcal V}$ the probability simplex over $\mathcal V$.
At each speculative position, let $P,Q\in\mathcal S_{\mathcal V}$ denote the
target and draft distributions after the complete sampling pipeline, including
top-$p$, top-$k$, and marginalized repetition-aware sampling (RAS)~\cite{chen2024vall}.
Let $R\in\mathcal S_{\mathcal V}$ denote the induced one-step output
distribution after proposal verification and rejection recovery.
RAPID directly maximizes expected acceptance under a KL-divergence budget $\Delta\ge0$ on the actual one-step output marginal:
\begin{equation}
\label{eq:final-kl-objective}
\begin{aligned}
R^\star \in
\arg\max_{R\in\mathcal S_{\mathcal V}}\quad
&\sum_{v\in\mathcal V}\min(R_v,Q_v) \\
\text{s.t.}\quad
&D_{\mathrm{KL}}(R\Vert P)\le\Delta.
\end{aligned}
\end{equation}
The objective measures the overlap between $R$ and $Q$, which equals the maximum acceptance probability for proposals drawn from $Q$.
We enforce strictly positive distributions in the projection kernel with a numerical probability floor followed by renormalization.
The optimizer has three cases, with the proof provided in
Appendix~\ref{app:final-kl-optimality}. If $\Delta=0$, then $R^\star=P$.
If $D_{\mathrm{KL}}(Q\Vert P)\le\Delta$, then $R^\star=Q$.
In the nontrivial regime $0<\Delta<D_{\mathrm{KL}}(Q\Vert P)$, the optimizer takes the form
\begin{equation}
\label{eq:optimal-clipping}
\begin{aligned}
R_v^\star&=\operatorname{clip}(Q_v,\,\,\ell P_v,\,\, uP_v), \\
0&<\ell<1<u.
\end{aligned}
\end{equation}
Here, $\operatorname{clip}(a,b,c)=\min(\max(a,b),c)$, and $\ell$ and $u$ are lower and upper likelihood-ratio thresholds chosen such that $R^\star$ is normalized and satisfies the KL constraint.
In the nontrivial projected regime, for a proposal $x\sim Q$, let $\alpha(x)$ denote its acceptance probability and $G$
the residual distribution used after rejection:
\begin{equation}
\label{eq:final-kl-accept-residual}
\begin{aligned}
\alpha(x)&=\min\!\left(1,\frac{uP_x}{Q_x}\right), \\
G_v&\propto(\ell P_v-Q_v)_{+}
\end{aligned}
\end{equation}
where $(z)_+=\max(z,0)$ and $G$ is normalized over $\mathcal{V}$.
When $R^\star=Q$, all proposals are accepted and no residual sampling is needed.
Strict SD is recovered at $\Delta=0$ by setting $\ell=u=1$.
The accepted and residual components sum to the marginal $R^\star$, so the KL constraint applies to the actual one-step output marginal.
The bonus token following a fully accepted block is sampled from $P$.

\subsection{Threshold Approximation and Implementation}
\label{sec:final-kl-solver}
Exact computation of $(\ell, u)$ is difficult because the active sets induced by clipping depend on the thresholds themselves.
Therefore, we approximate $(\ell,u)$ with a bounded-pass approximation consisting of a second-order initialization and a fixed number of Newton updates, without sorting the full vocabulary.
Our custom Triton implementation in vLLM~\cite{kwon2023efficient} avoids materializing $R$ and stores
only $O(1)$ additional state per verifier row.
We defer the complete update equations, numerical safeguards, pseudocode, fallbacks, and implementation details to Appendix~\ref{app:final-kl-solver}.

\subsection{Target-Trajectory Distillation}
\label{sec:target-trajectory-distillation}
For each training prompt, the frozen target model generates an offline speech-token trajectory using the same inference sampling configuration. 
We teacher-force the draft model on those trajectories and minimize the KL
divergence from the frozen target's raw-softmax distribution to the draft
distribution, before applying top-$p$, top-$k$, and RAS filtering.
Compared with distillation on ground-truth sequences, this reduces train-test mismatch and improves draft-target
alignment, increasing RAPID's acceptance under the actual operating conditions.

\begin{table*}[t]
    \definecolor{rapidbg}{HTML}{D9F0EC}
    \centering
    \renewcommand{\arraystretch}{1.0}
    \setlength{\tabcolsep}{17pt}
    \resizebox{1.0\linewidth}{!}{%
    \begin{tabular}{lccccc}
        \toprule
        \textbf{Method} & \textbf{Speedup} $\uparrow$ & \textbf{WER} $\downarrow$ & \textbf{SIM} $\uparrow$ & \textbf{UTMOS} $\uparrow$ & \textbf{Accepted Tok.} $\uparrow$ \\
        \midrule
        CosyVoice3 (Target)                     & 1.00$\times$ & 2.23 & 0.695 & 3.97 & 1.00 \\
        \midrule
        CE Drafter                              & 1.29$\times$ & 2.30 & 0.695 & 3.95 & 1.92 \\
        \quad + SSD ($\beta=0.12$)              & 1.46$\times$ & 4.70 & 0.686 & 3.94 & 2.17 \\
        \quad + PCG ($\theta=0.075$)            & -- & 3.29 & 0.693 & 3.90 & 2.06 \\
        \quad + Cactus ($\delta=0.05$)          & 1.60$\times$ & 3.22 & 0.686 & 3.94 & 2.44 \\
        \rowcolor{rapidbg}\quad + RAPID ($\Delta=0.4$) & 1.62$\times$ & 3.04 & 0.684 & 3.95 & 2.50 \\
        \midrule
        KD Drafter                              & 1.41$\times$ & 2.29 & 0.693 & 3.94 & 2.12 \\
        \quad + SSD ($\beta=0.12$)              & 1.54$\times$ & 3.76 & 0.691 & 3.93 & 2.36 \\
        \quad + PCG ($\theta=0.075$)            & -- & 3.24 & 0.693 & 3.91 & 2.24 \\
        \quad + Cactus ($\delta=0.05$)          & 1.66$\times$ & 3.56 & 0.685 & 3.95 & 2.66 \\
        \rowcolor{rapidbg}\quad + RAPID ($\Delta=0.4$) & 1.68$\times$ & 3.15 & 0.686 & 3.94 & 2.70 \\
        \midrule
        Target Traj. Drafter                    & 1.47$\times$ & 2.22 & 0.698 & 3.95 & 2.18 \\
        \quad + SSD ($\beta=0.12$)              & 1.63$\times$ & 3.00 & 0.692 & 3.96 & 2.45 \\
        \quad + PCG ($\theta=0.075$)            & -- & 2.68 & 0.693 & 3.93 & 2.32 \\
        \quad + Cactus ($\delta=0.05$)          & 1.86$\times$ & 2.78 & 0.683 & 3.97 & 2.82 \\
        \rowcolor{rapidbg}\quad + RAPID ($\Delta=0.4$) & 1.87$\times$ & 2.59 & 0.686 & 3.97 & 2.88 \\
        \bottomrule
    \end{tabular}%
    }
    \caption{Single-run results on 1,088 Seed-TTS-eval utterances. WER follows the Seed-TTS evaluation protocol. All rows use identical prompts, per-utterance sampling seeds, and top-$p$/top-$k$/RAS settings. Speedup is based on vLLM generation time relative to the target-only run; Accepted Tok. is the mean number of output tokens per decoding step. PCG speedup is omitted because its implementation is not optimized.}
    \label{tab:seedtts_results}
\end{table*}

\begin{table*}[t]
    \definecolor{rapidbg}{HTML}{D9F0EC}
    \centering
    \renewcommand{\arraystretch}{1.0}
    \setlength{\tabcolsep}{11pt}
    \newcommand{\meanstd}[2]{#1\,{\footnotesize$\pm$#2}}
    \resizebox{1.0\linewidth}{!}{%
    \begin{tabular}{lccccc}
        \toprule
        \textbf{Method} & \textbf{Speedup} $\uparrow$ & \textbf{WER} $\downarrow$ & \textbf{SIM} $\uparrow$ & \textbf{UTMOS} $\uparrow$ & \textbf{Accepted Tok.} $\uparrow$ \\
        \midrule
        CosyVoice3 (Target)                          & 1.00$\times$ & \meanstd{1.986}{0.068} & \meanstd{0.694}{0.000} & \meanstd{4.277}{0.006} & 1.000                 \\
        \midrule
        Target Traj. Drafter                         & 1.57$\times$ & \meanstd{2.048}{0.122} & \meanstd{0.695}{0.001} & \meanstd{4.280}{0.003} & \meanstd{2.303}{0.007} \\
        \quad + SSD ($\beta=0.12$)                    & 1.73$\times$ & \meanstd{2.710}{0.194} & \meanstd{0.691}{0.001} & \meanstd{4.282}{0.002} & \meanstd{2.576}{0.003} \\
        \quad + PCG ($\theta=0.075$)                  & --          & \meanstd{2.517}{0.062} & \meanstd{0.694}{0.001} & \meanstd{4.263}{0.005} & \meanstd{2.424}{0.001} \\
        \quad + Cactus ($\delta=0.05$)                & 1.96$\times$ & \meanstd{2.135}{0.102} & \meanstd{0.687}{0.001} & \meanstd{4.291}{0.002} & \meanstd{2.954}{0.002} \\
        \rowcolor{rapidbg}\quad + RAPID ($\Delta=0.4$) & 1.96$\times$ & \meanstd{2.120}{0.152} & \meanstd{0.687}{0.001} & \meanstd{4.293}{0.000} & \meanstd{3.003}{0.004} \\
        \bottomrule
    \end{tabular}%
    }
    \caption{Three-run results on the 1,127-pair LibriSpeech-PC test-clean subset.
    WER, SIM, UTMOS, and Accepted Tok. are reported.
    WER follows the same protocol as F5-TTS; all other evaluation settings follow Table~\ref{tab:seedtts_results}.}
    \label{tab:librispeech_results}
\end{table*}

\section{Experiments}\label{sec:experiment}

\subsection{Experimental Setup}\label{sec:exp:setup}
We use CosyVoice3 0.5B~\cite{du2025cosyvoice} as the target model.
We construct a lightweight drafter with three decoder layers initialized from the target model, reusing the embedding layer and output head.
The drafter includes the first and last decoder layers together with the intermediate layer exhibiting the strongest text-speech alignment.
Drafter layers are trained with the target-trajectory distillation described in Section~\ref{sec:target-trajectory-distillation} using LibriTTS~\cite{zen2019libritts} text prompts. 
For comparison, we train two additional drafters with the same architecture on ground-truth LibriTTS sequences using cross-entropy and KL divergence.

\begin{figure*}[t]
    \centering
    \begin{subfigure}[t]{0.475\textwidth}
        \centering
        \includegraphics[width=\linewidth]{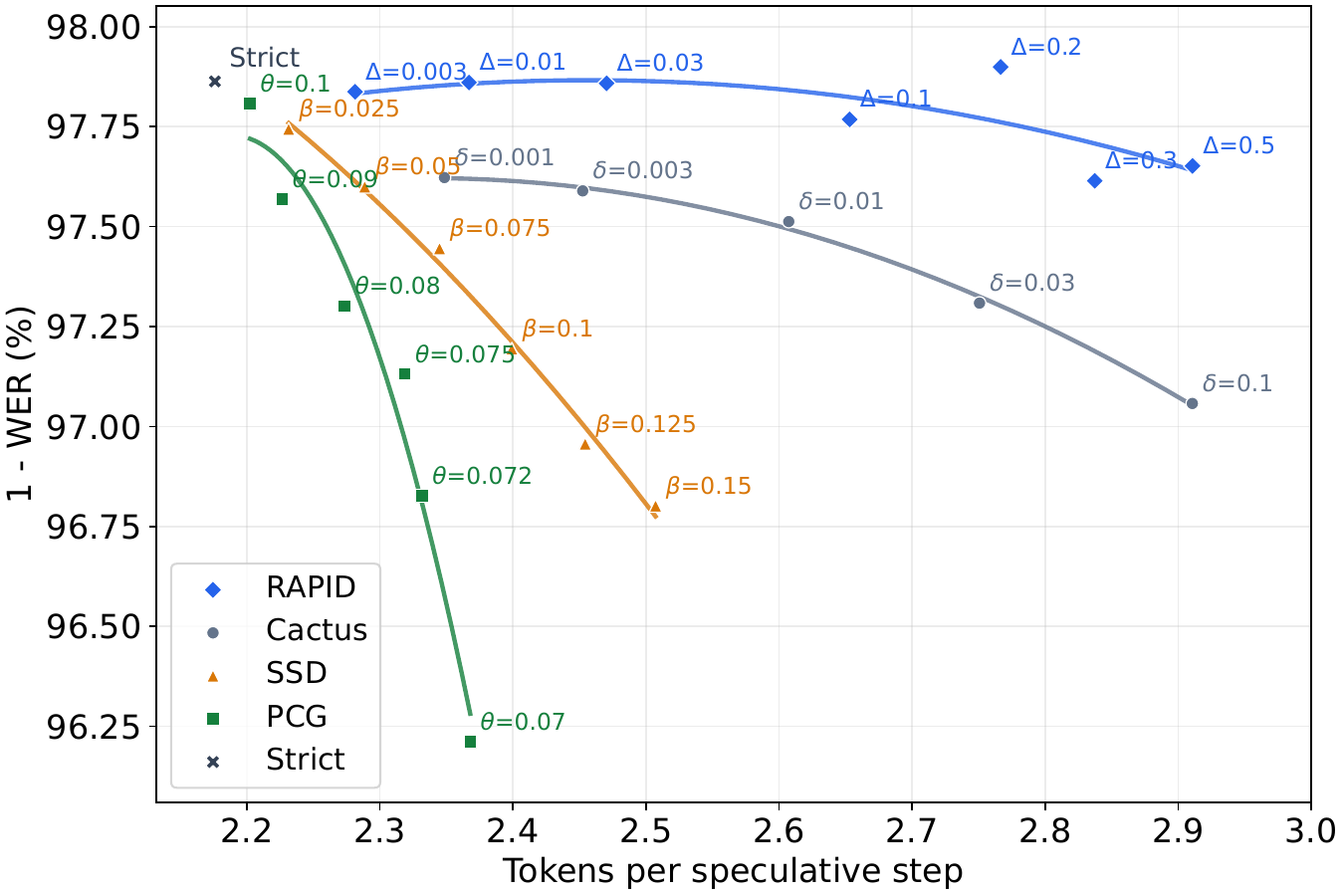}
        \caption{Comparison of relaxation methods}
        \label{fig:analysis-tradeoff-a}
    \end{subfigure}
    \hfill
    \begin{subfigure}[t]{0.475\textwidth}
        \centering
        \includegraphics[width=\linewidth]{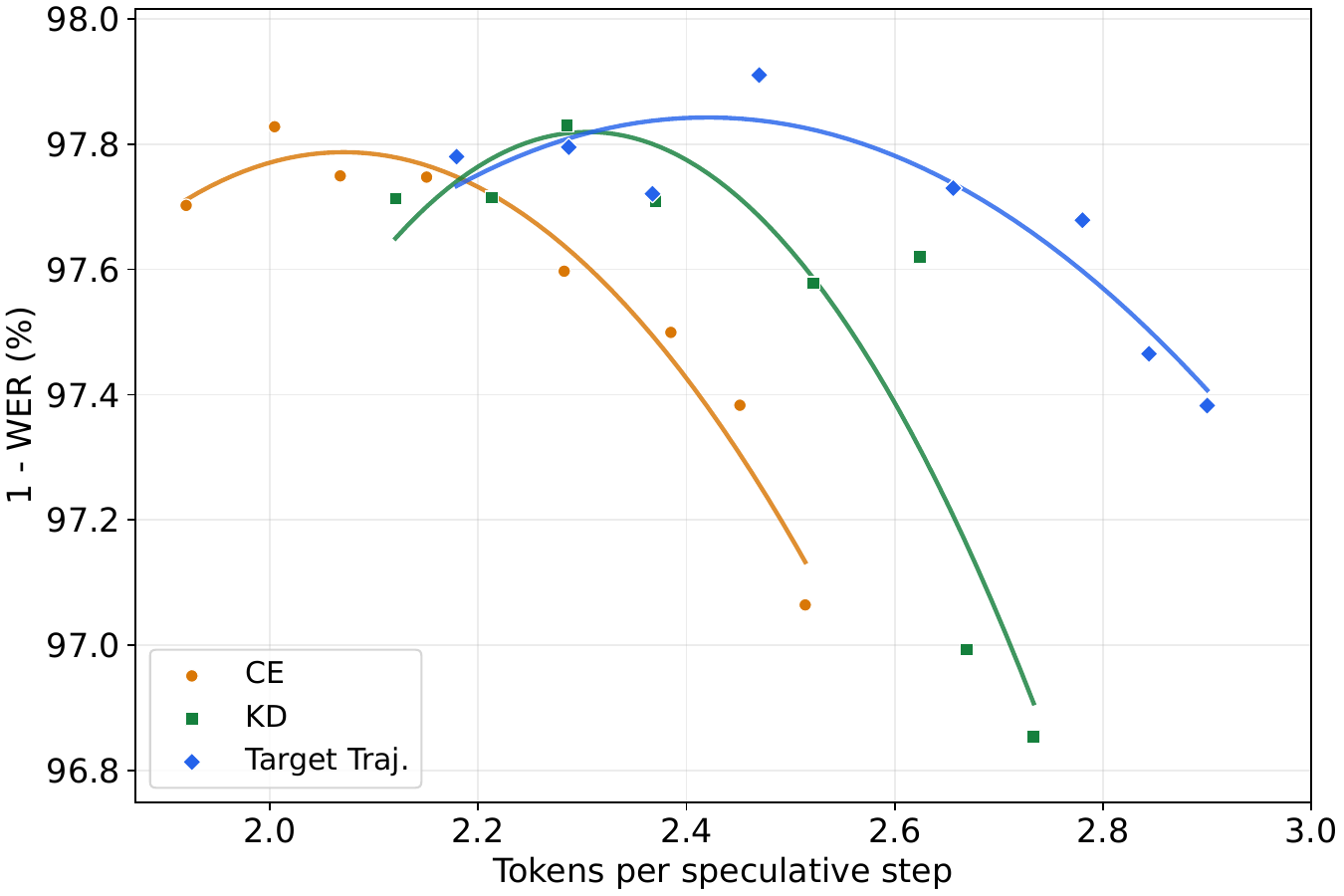}
        \caption{Comparison of drafters}
        \label{fig:analysis-tradeoff-b}
    \end{subfigure}
    \caption{Trade-offs between WER and tokens per speculative step on Seed-TTS-eval. Higher and farther right is better. (a) Comparison of relaxation methods using the Target Traj. Drafter. (b) RAPID with the CE, KD, and Target Traj. Drafters, evaluated at the RAPID parameter settings in (a) together with the strict $\Delta=0$ point.}
    \label{fig:analysis-tradeoff}
\end{figure*}

\begin{figure*}[t]
    \centering
    \includegraphics[width=0.925\textwidth]{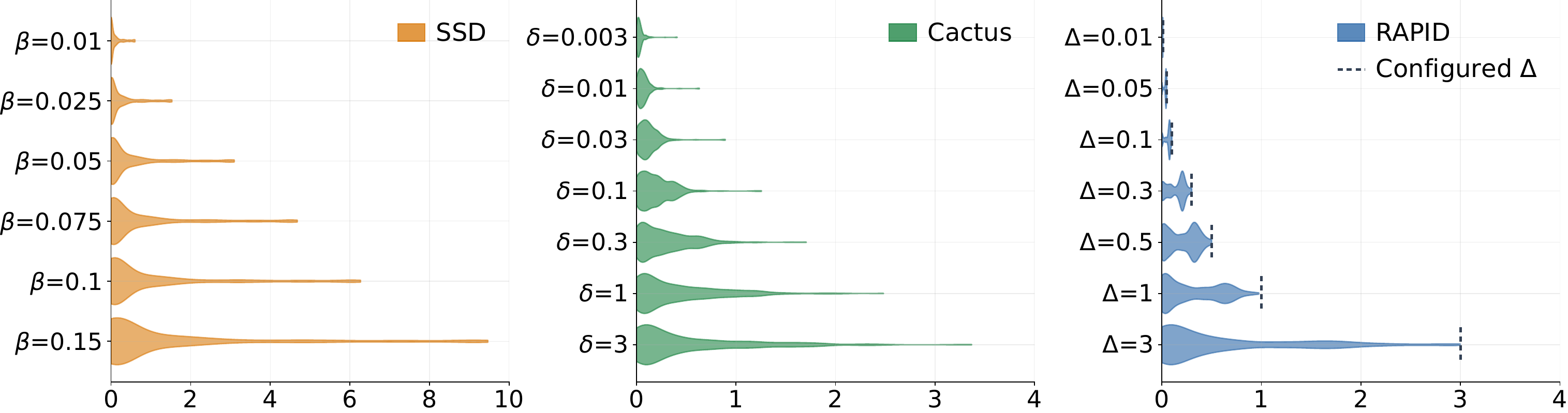}
    \caption{One-step output-distribution divergence across decoding positions for SSD, Cactus, and RAPID at different relaxation settings. Each density shows $D_{\mathrm{KL}}(R\Vert P)$ between the actual output marginal $R$ and target distribution $P$. Dashed lines indicate the configured $\Delta$ for RAPID.}
    \label{fig:analysis-motivation}
\end{figure*}

\subsection{Evaluation}
We evaluate RAPID on Seed-TTS-eval~\cite{anastassiou2024seed} and a
LibriSpeech-PC subset~\cite{chen2025f5,meister2023librispeech}, comparing it
with SSD~\cite{lin2025accelerating}, PCG~\cite{yanuka2026principled}, and Cactus~\cite{hao2026cactus}.
We report word error rate (WER), speaker similarity (SIM), UTMOS, accepted tokens per step, and vLLM speedup relative to target-only inference.
Complete sampling and evaluation protocols are provided in Appendix~\ref{app:evaluation}.

\subsection{Results}\label{sec:result}
We refer to the model trained with target-trajectory distillation as the \emph{Target Traj. Drafter} and to the two ground-truth baselines as the CE and KD Drafters.
Tables~\ref{tab:seedtts_results} and~\ref{tab:librispeech_results} summarize the results on Seed-TTS-eval and LibriSpeech-PC.
Under strict SD, the CE, KD, and Target Traj. Drafters accept 1.92, 2.12, and 2.18 tokens per step, corresponding to speedups of 1.29×, 1.41×, and 1.47×, respectively.
See Appendix~\ref{app:additional_analysis} for more experiments, including human evaluation, runtime-quality trade-offs, and solver accuracy.

RAPID provides the strongest speed–quality trade-off among the evaluated relaxation methods. 
With the Target Traj. Drafter, RAPID achieves a 1.87× speedup with 2.59 WER on Seed-TTS-eval, compared with 1.86× and 2.78 WER for Cactus. 
On LibriSpeech-PC, both methods reach a 1.96× speedup, while RAPID achieves a lower WER of 2.120 versus 2.135. 
RAPID also preserves UTMOS, although SIM shows small and inconsistent degradation relative to the competing methods.

\subsection{Speed-Quality Trade-off}\label{sec:analysis}
Figure~\ref{fig:analysis-tradeoff-a} compares the trade-off between WER and tokens per step. 
RAPID shows the strongest empirical frontier, producing more tokens per step at comparable WER or lower WER at similar tokens per step. 
Cactus comes closest to RAPID but degrades more rapidly as the relaxation strength increases, whereas RAPID exhibits little WER degradation up to
$\Delta=0.2$.

Figure~\ref{fig:analysis-tradeoff-b} compares RAPID across the three drafters.
The Target Traj. Drafter extends the trade-off frontier farthest with the largest speedup gain and the smallest WER increase, consistent with Table~\ref{tab:drafter_ablation}.
These results suggest that alignment with the target distribution allows RAPID to approach the draft distribution with a smaller KL budget, demonstrating the importance of target-trajectory distillation. 
Each drafter also exhibits at least one relaxed operating point with lower WER than strict SD, indicating that mild relaxation can occasionally improve recognition accuracy.

\subsection{Explicit KL Divergence Bound}
\label{sec:explicit-kl-analysis}
Figure~\ref{fig:analysis-motivation} compares the empirical per-step
$D_{\mathrm{KL}}(R\Vert P)$ distributions produced by SSD, Cactus, and RAPID under different relaxation settings.
SSD exhibits pronounced long tails, allowing some decoding positions to deviate substantially from the target distribution even at moderate relaxation strengths.
Cactus reduces these tails but produces high-divergence outliers. 
In contrast, RAPID's measured KL values remain within the configured $\Delta$ (indicated by the dashed lines in Figure~\ref{fig:analysis-motivation}), providing explicit and interpretable control over the distribution shift induced by relaxation.

\section{Conclusion}\label{sec:conclusion}
We introduced RAPID, which accelerates speculative decoding in LLM-based TTS by maximizing the expected draft acceptance rate under an explicit KL-divergence constraint.
We further distilled the draft model on target-generated trajectories to improve draft-target alignment and maximize the token acceptance rate.
Combined with the target trajectory drafter, RAPID achieves up to a 1.96$\times$ speedup over target-only inference and provides a better speed-quality trade-off than existing relaxation methods.

\clearpage
\newpage
\section*{Limitations}
Our evaluation has several limitations in evaluation scope and applicability.
First, our main experiments use CosyVoice3 0.5B as the target model, with additional evaluation on IndexTTS2.
Although the results consistently support RAPID, further evaluation is needed to determine whether the improvements generalize to a broader range of LLM-based TTS models.
Second, RAPID accelerates the autoregressive LLM decoding stage rather than the entire TTS pipeline.
Because the subsequent flow decoder and vocoder are unchanged, their runtime may limit the achievable end-to-end speedup.
Finally, RAPID is orthogonal to the drafter architecture, but its combination with recent drafting methods
has not yet been evaluated.

\section*{Ethics Statement}
RAPID accelerates existing TTS systems rather than introducing new speech synthesis capabilities. 
All training and evaluation data come from publicly available corpora (LibriTTS, Seed-TTS-eval, and LibriSpeech-PC), which are standard benchmarks in speech research; no new human voice data were collected, and no personally identifiable information is involved beyond what these public corpora contain.
We follow the intended research use of these datasets and the target model.
As with TTS research in general, synthesized speech should be deployed with appropriate safeguards such as speaker consent and synthetic-speech detection.

\section*{Acknowledgments}
This work was partly supported by the National Research Foundation of Korea (NRF) grant funded by the Korea government (MSIT) (RS-2026-25602529). This work was also partly supported by the Institute of Information \& Communications Technology Planning \& Evaluation (IITP) grants funded by the Korea government (MSIT) (IITP-2026-RS-2026-25615334, AI Star Fellowship Support Program; RS-2019-II190421, Artificial Intelligence Graduate School Program (Sungkyunkwan University)). This work was also partly supported by the Institute of Information \& Communications Technology Planning \& Evaluation (IITP, AI Computing Support Project for R\&D) grant funded by the Korea government (MSIT) (High-Performance Research AI Computing Infrastructure Support at the 2 PFLOPS Scale, 25\%).

\bibliography{reference}

@inproceedings{leviathan2023fast,
  title={Fast inference from transformers via speculative decoding},
  author={Leviathan, Yaniv and Kalman, Matan and Matias, Yossi},
  booktitle={International Conference on Machine Learning},
  pages={19274--19286},
  year={2023},
  organization={PMLR}
}

@inproceedings{lin2025accelerating,
  title={Accelerating Autoregressive Speech Synthesis Inference With Speech Speculative Decoding},
  author={Lin, Zijian and Zhang, Yang and Yuan, Yougen and Yan, Yuming and Liu, Jinjiang and Wu, Zhiyong and Hu, Pengfei and Yu, Qun},
  booktitle={Proc. Interspeech 2025},
  pages={5533--5537},
  year={2025}
}

@inproceedings{yanuka2026principled,
  title={Principled Coarse-Grained Acceptance For Speculative Decoding In Speech},
  author={Yanuka, Moran and Dixon, Paul and Finkelshtein, Eyal and Rotman, Daniel and Giryes, Raja},
  booktitle={ICASSP 2026-2026 IEEE International Conference on Acoustics, Speech and Signal Processing (ICASSP)},
  pages={16692--16696},
  year={2026},
  organization={IEEE}
}

@article{anastassiou2024seed,
  title={Seed-tts: A family of high-quality versatile speech generation models},
  author={Anastassiou, Philip and Chen, Jiawei and Chen, Jitong and Chen, Yuanzhe and Chen, Zhuo and Chen, Ziyi and Cong, Jian and Deng, Lelai and Ding, Chuang and Gao, Lu and others},
  journal={arXiv preprint arXiv:2406.02430},
  year={2024}
}

@inproceedings{chen2025f5,
  title={F5-tts: A fairytaler that fakes fluent and faithful speech with flow matching},
  author={Chen, Yushen and Niu, Zhikang and Ma, Ziyang and Deng, Keqi and Wang, Chunhui and Zhao, Jian and Yu, Kai and Chen, Xie},
  booktitle={Proceedings of the 63rd Annual Meeting of the Association for Computational Linguistics (Volume 1: Long Papers)},
  pages={6255--6271},
  year={2025}
}

@inproceedings{meister2023librispeech,
  title={Librispeech-pc: Benchmark for evaluation of punctuation and capitalization capabilities of end-to-end asr models},
  author={Meister, Aleksandr and Novikov, Matvei and Karpov, Nikolay and Bakhturina, Evelina and Lavrukhin, Vitaly and Ginsburg, Boris},
  booktitle={2023 IEEE automatic speech recognition and understanding workshop (ASRU)},
  pages={1--7},
  year={2023},
  organization={IEEE}
}

@article{chen2022wavlm,
  title={Wavlm: Large-scale self-supervised pre-training for full stack speech processing},
  author={Chen, Sanyuan and Wang, Chengyi and Chen, Zhengyang and Wu, Yu and Liu, Shujie and Chen, Zhuo and Li, Jinyu and Kanda, Naoyuki and Yoshioka, Takuya and Xiao, Xiong and others},
  journal={IEEE Journal of Selected Topics in Signal Processing},
  volume={16},
  number={6},
  pages={1505--1518},
  year={2022},
  publisher={IEEE}
}

@article{saeki2022utmos,
  title={Utmos: Utokyo-sarulab system for voicemos challenge 2022},
  author={Saeki, Takaaki and Xin, Detai and Nakata, Wataru and Koriyama, Tomoki and Takamichi, Shinnosuke and Saruwatari, Hiroshi},
  journal={arXiv preprint arXiv:2204.02152},
  year={2022}
}

@article{chen2024vall,
  title={Vall-e 2: Neural codec language models are human parity zero-shot text to speech synthesizers},
  author={Chen, Sanyuan and Liu, Shujie and Zhou, Long and Liu, Yanqing and Tan, Xu and Li, Jinyu and Zhao, Sheng and Qian, Yao and Wei, Furu},
  journal={arXiv preprint arXiv:2406.05370},
  year={2024}
}

@article{zen2019libritts,
  title={Libritts: A corpus derived from librispeech for text-to-speech},
  author={Zen, Heiga and Dang, Viet and Clark, Rob and Zhang, Yu and Weiss, Ron J and Jia, Ye and Chen, Zhifeng and Wu, Yonghui},
  journal={arXiv preprint arXiv:1904.02882},
  year={2019}
}

@article{du2025cosyvoice,
  title={Cosyvoice 3: Towards in-the-wild speech generation via scaling-up and post-training},
  author={Du, Zhihao and Gao, Changfeng and Wang, Yuxuan and Yu, Fan and Zhao, Tianyu and Wang, Hao and Lv, Xiang and Wang, Hui and Ni, Chongjia and Shi, Xian and others},
  journal={arXiv preprint arXiv:2505.17589},
  year={2025}
}

@article{ye2025llasa,
  title={Llasa: Scaling train-time and inference-time compute for llama-based speech synthesis},
  author={Ye, Zhen and Zhu, Xinfa and Chan, Chi-Min and Wang, Xinsheng and Tan, Xu and Lei, Jiahe and Peng, Yi and Liu, Haohe and Jin, Yizhu and Dai, Zheqi and others},
  journal={arXiv preprint arXiv:2502.04128},
  year={2025}
}

@article{wang2023neural,
  title={Neural codec language models are zero-shot text to speech synthesizers},
  author={Chen, Sanyuan and Wang, Chengyi and Wu, Yu and Zhang, Ziqiang and Zhou, Long and Liu, Shujie and Chen, Zhuo and Liu, Yanqing and Wang, Huaming and Li, Jinyu and He, Lei and Zhao, Sheng and Wei, Furu},
  journal={IEEE Transactions on Audio, Speech and Language Processing},
  volume={33},
  pages={705--718},
  year={2025},
  publisher={IEEE}
}

@inproceedings{li2025fast,
  title={Fast and high-quality auto-regressive speech synthesis via speculative decoding},
  author={Li, Bohan and Wang, Hankun and Zhang, Situo and Guo, Yiwei and Yu, Kai},
  booktitle={ICASSP 2025-2025 IEEE International Conference on Acoustics, Speech and Signal Processing (ICASSP)},
  pages={1--5},
  year={2025},
  organization={IEEE}
}

@inproceedings{nguyen2025accelerating,
  title={Accelerating codec-based speech synthesis with multi-token prediction and speculative decoding},
  author={Nguyen, Tan Dat and Kim, Ji-Hoon and Choi, Jeongsoo and Choi, Shukjae and Park, Jinseok and Lee, Younglo and Chung, Joon Son},
  booktitle={ICASSP 2025-2025 IEEE International Conference on Acoustics, Speech and Signal Processing (ICASSP)},
  pages={1--5},
  year={2025},
  organization={IEEE}
}

@article{hu2026qwen3,
  title={Qwen3-tts technical report},
  author={Hu, Hangrui and Zhu, Xinfa and He, Ting and Guo, Dake and Zhang, Bin and Wang, Xiong and Guo, Zhifang and Jiang, Ziyue and Hao, Hongkun and Guo, Zishan and Zhang, Xinyu and Zhang, Pei and Yang, Baosong and Xu, Jin and Zhou, Jingren and Lin, Junyang },
  journal={arXiv preprint arXiv:2601.15621},
  year={2026}
}

@article{hao2026cactus,
  title={Cactus: Accelerating Auto-Regressive Decoding with Constrained Acceptance Speculative Sampling},
  author={Hao, Yongchang and Mou, Lili},
  journal={arXiv preprint arXiv:2604.04987},
  year={2026}
}

@inproceedings{
cai2024medusa,
title={Medusa: Simple {LLM} Inference Acceleration Framework with Multiple Decoding Heads},
author={Tianle Cai and Yuhong Li and Zhengyang Geng and Hongwu Peng and Jason D. Lee and Deming Chen and Tri Dao},
booktitle={Forty-first International Conference on Machine Learning},
year={2024},
}

@inproceedings{liu2025analyzing,
    title = "Analyzing and Mitigating Inconsistency in Discrete Speech Tokens for Neural Codec Language Models",
    author = "Liu, Wenrui  and
      Guo, Zhifang  and
      Xu, Jin  and
      Lv, Yuanjun  and
      Chu, Yunfei  and
      Liu, Zemin  and
      Lin, Junyang",
    booktitle = "Proceedings of the 63rd Annual Meeting of the Association for Computational Linguistics (Volume 1: Long Papers)",
    year = "2025",
    pages = "31035--31046",
}

@inproceedings{kwon2023efficient,
  title={Efficient Memory Management for Large Language Model Serving with PagedAttention},
  author={Woosuk Kwon and Zhuohan Li and Siyuan Zhuang and Ying Sheng and Lianmin Zheng and Cody Hao Yu and Joseph E. Gonzalez and Hao Zhang and Ion Stoica},
  booktitle={Proceedings of the ACM SIGOPS 29th Symposium on Operating Systems Principles},
  year={2023}
}

@inproceedings{radford2023robust,
  title={Robust speech recognition via large-scale weak supervision},
  author={Radford, Alec and Kim, Jong Wook and Xu, Tao and Brockman, Greg and McLeavey, Christine and Sutskever, Ilya},
  booktitle={International conference on machine learning},
  pages={28492--28518},
  year={2023},
  organization={PMLR}
}

@article{chen2023accelerating,
  title={Accelerating large language model decoding with speculative sampling},
  author={Chen, Charlie and Borgeaud, Sebastian and Irving, Geoffrey and Lespiau, Jean-Baptiste and Sifre, Laurent and Jumper, John},
  journal={arXiv preprint arXiv:2302.01318},
  year={2023}
}

@article{li2024eagle,
  title={{EAGLE}: Speculative sampling requires rethinking feature uncertainty},
  author={Li, Yuhui and Wei, Fangyun and Zhang, Chao and Zhang, Hongyang},
  journal={arXiv preprint arXiv:2401.15077},
  year={2024}
}

@inproceedings{li2024eagle2,
  title={{EAGLE-2}: Faster inference of language models with dynamic draft trees},
  author={Li, Yuhui and Wei, Fangyun and Zhang, Chao and Zhang, Hongyang},
  booktitle={Proceedings of the 2024 Conference on Empirical Methods in Natural Language Processing},
  pages={7421--7432},
  year={2024}
}

@article{fu2024break,
  title={Break the sequential dependency of {LLM} inference using lookahead decoding},
  author={Fu, Yichao and Bailis, Peter and Stoica, Ion and Zhang, Hao},
  journal={arXiv preprint arXiv:2402.02057},
  year={2024}
}

@inproceedings{elhoushi2024layerskip,
  title={{LayerSkip}: Enabling early exit inference and self-speculative decoding},
  author={Elhoushi, Mostafa and Shrivastava, Akshat and Liskovich, Diana and Hosmer, Basil and Wasti, Bram and Lai, Liangzhen and Mahmoud, Anas and Acun, Bilge and Agarwal, Saurabh and Roman, Ahmed and others},
  booktitle={Proceedings of the 62nd Annual Meeting of the Association for Computational Linguistics (Volume 1: Long Papers)},
  pages={12622--12642},
  year={2024}
}

@article{miao2023specinfer,
  title={{SpecInfer}: Accelerating generative large language model serving with tree-based speculative inference and verification},
  author={Miao, Xupeng and Oliaro, Gabriele and Zhang, Zhihao and Cheng, Xinhao and Wang, Zeyu and Zhang, Zhengxin and Wong, Rae Ying Yee and Zhu, Alan and Yang, Lijie and Shi, Xiaoxiang and others},
  journal={arXiv preprint arXiv:2305.09781},
  year={2023}
}

@article{chen2024sequoia,
  title={{Sequoia}: Scalable, robust, and hardware-aware speculative decoding},
  author={Chen, Zhuoming and May, Avner and Svirschevski, Ruslan and Huang, Yuhsun and Ryabinin, Max and Jia, Zhihao and Chen, Beidi},
  journal={arXiv preprint arXiv:2402.12374},
  year={2024}
}

@article{huang2024specdecpp,
  title={{SpecDec++}: Boosting speculative decoding via adaptive candidate lengths},
  author={Huang, Kaixuan and Guo, Xudong and Wang, Mengdi},
  journal={arXiv preprint arXiv:2405.19715},
  year={2024}
}

@inproceedings{bachmann2025judge,
  title={Judge decoding: Faster speculative sampling requires going beyond model alignment},
  author={Bachmann, Gregor and Anagnostidis, Sotiris and Pumarola, Albert and Georgopoulos, Markos and Sanakoyeu, Artsiom and Du, Yuming and Sch{\"o}nfeld, Edgar and Thabet, Ali and Kohler, Jonas},
  booktitle={International Conference on Learning Representations},
  volume={2025},
  pages={40894--40914},
  year={2025}
}

@inproceedings{jang2025lantern,
  title={Lantern: Accelerating visual autoregressive models with relaxed speculative decoding},
  author={Jang, Doohyuk and Park, Sihwan and Yang, June Yong and Jung, Yeonsung and Yun, Jihun and Kundu, Souvik and Kim, Sung-Yub and Yang, Eunho},
  booktitle={International Conference on Learning Representations},
  volume={2025},
  pages={37871--37900},
  year={2025}
}

@inproceedings{li2026annealed,
  title={Annealed relaxation of speculative decoding for faster autoregressive image generation},
  author={Li, Xingyao and Zhang, Fengzhuo and Du, Cunxiao and Ji, Hui},
  booktitle={Proceedings of the AAAI Conference on Artificial Intelligence},
  volume={40},
  number={28},
  pages={23212--23220},
  year={2026}
}

@article{sun2023spectr,
  title={Spectr: Fast speculative decoding via optimal transport},
  author={Sun, Ziteng and Suresh, Ananda Theertha and Ro, Jae Hun and Beirami, Ahmad and Jain, Himanshu and Yu, Felix},
  journal={Advances in Neural Information Processing Systems},
  volume={36},
  pages={30222--30242},
  year={2023}
}

@inproceedings{sun2025block,
  title={Block verification accelerates speculative decoding},
  author={Sun, Ziteng and Mendlovic, Uri and Leviathan, Yaniv and Aharoni, Asaf and Ro, Jae H and Beirami, Ahmad and Suresh, Ananda Theertha},
  booktitle={International Conference on Learning Representations},
  volume={2025},
  pages={24965--24994},
  year={2025}
}

@article{khisti2024multi,
  title={Multi-draft speculative sampling: Canonical architectures and theoretical limits},
  author={Khisti, Ashish and Ebrahimi, M Reza and Dbouk, Hassan and Behboodi, Arash and Memisevic, Roland and Louizos, Christos},
  journal={arXiv preprint arXiv:2410.18234},
  year={2024}
}

@inproceedings{zhou2024distillspec,
  title={Distillspec: Improving speculative decoding via knowledge distillation},
  author={Zhou, Yongchao and Lyu, Kaifeng and Rawat, Ankit Singh and Menon, Aditya Krishna and Rostamizadeh, Afshin and Kumar, Sanjiv and Kagy, Jean-Fran{\c{c}}ois and Agarwal, Rishabh},
  booktitle={International Conference on Learning Representations},
  volume={2024},
  pages={32011--32050},
  year={2024}
}

@article{liu2023online,
  title={Online speculative decoding},
  author={Liu, Xiaoxuan and Hu, Lanxiang and Bailis, Peter and Cheung, Alvin and Deng, Zhijie and Stoica, Ion and Zhang, Hao},
  journal={arXiv preprint arXiv:2310.07177},
  year={2023}
}

@inproceedings{kim2016sequence,
  title={Sequence-level knowledge distillation},
  author={Kim, Yoon and Rush, Alexander M},
  booktitle={Proceedings of the 2016 conference on empirical methods in natural language processing},
  pages={1317--1327},
  year={2016}
}

@inproceedings{agarwal2024policy,
  title={On-policy distillation of language models: Learning from self-generated mistakes},
  author={Agarwal, Rishabh and Vieillard, Nino and Zhou, Yongchao and Stanczyk, Piotr and Ramos Garea, Sabela and Geist, Matthieu and Bachem, Olivier},
  booktitle={International Conference on Learning Representations},
  volume={2024},
  pages={21246--21263},
  year={2024}
}

@article{gu2023minillm,
  title={Minillm: On-policy distillation of large language models},
  author={Gu, Yuxian and Dong, Li and Wei, Furu and Huang, Minlie},
  journal={arXiv preprint arXiv:2306.08543},
  year={2023}
}

@InProceedings{pmlr-v15-ross11a,
  title = 	 {A Reduction of Imitation Learning and Structured Prediction to No-Regret Online Learning},
  author = 	 {Ross, Stephane and Gordon, Geoffrey and Bagnell, Drew},
  booktitle = 	 {Proceedings of the Fourteenth International Conference on Artificial Intelligence and Statistics},
  pages = 	 {627--635},
  year = 	 {2011},
  editor = 	 {Gordon, Geoffrey and Dunson, David and Dudík, Miroslav},
  volume = 	 {15},
  series = 	 {Proceedings of Machine Learning Research},
  address = 	 {Fort Lauderdale, FL, USA},
  month = 	 {11--13 Apr},
  publisher =    {PMLR},
}

@article{bengio2015scheduled,
  title={Scheduled sampling for sequence prediction with recurrent neural networks},
  author={Bengio, Samy and Vinyals, Oriol and Jaitly, Navdeep and Shazeer, Noam},
  journal={Advances in neural information processing systems},
  volume={28},
  year={2015}
}

@article{kim2023speculative,
  title={Speculative decoding with big little decoder},
  author={Kim, Sehoon and Mangalam, Karttikeya and Moon, Suhong and Malik, Jitendra and Mahoney, Michael W and Gholami, Amir and Keutzer, Kurt},
  journal={Advances in Neural Information Processing Systems},
  volume={36},
  pages={39236--39256},
  year={2023}
}

\newpage
\appendix
\clearpage
\newpage

\section{Related Work}\label{sec:related}
\subsection{Speculative Decoding}
Speculative decoding (SD) accelerates autoregressive inference by proposing multiple future tokens and verifying them in parallel.
Speculative sampling combines parallel scoring with modified rejection sampling to preserve the target model's output distribution~\citep{leviathan2023fast, chen2023accelerating}.
Subsequent work improves drafting through extra decoding heads, feature-level autoregression, and dynamic draft trees~\citep{cai2024medusa, li2024eagle, li2024eagle2}.
Other work explores exact parallel decoding, self-speculative decoding, tree-based verification, hardware-aware optimization, and adaptive candidate lengths~\citep{fu2024break, elhoushi2024layerskip, miao2023specinfer, chen2024sequoia, huang2024specdecpp}.
Their lossless or exact variants preserve either the target model's output distribution or its decoded output.
These pipeline advances are therefore orthogonal to our relaxation under a prescribed distribution-shift budget.

\subsection{Speculative Decoding for TTS}
SD is challenging in autoregressive TTS because perceptually equivalent speech can correspond to different discrete-token sequences, reducing exact token matches between the draft and target models~\citep{liu2025analyzing, yanuka2026principled}.
Speech-specific systems use draft heads or multi-token prediction with Viterbi-based sequence selection~\citep{li2025fast, nguyen2025accelerating}.
SSD adds a constant bias to the acceptance ratio~\citep{lin2025accelerating}.
PCG performs exact rejection sampling over acoustic similarity groups but retains the draft proposal within an accepted group~\citep{yanuka2026principled}.

\subsection{Relaxed and Distribution-Controlled Acceptance}
Prior methods relax or replace exact verification through typical acceptance, fallback and rollback policies, learned judge modules, or token interchangeability in latent space~\citep{cai2024medusa, kim2023speculative, bachmann2025judge, jang2025lantern}.
LANTERN imposes a total-variation bound~\citep{jang2025lantern}.
COOL-SD instead derives an optimal resampling distribution by minimizing an upper bound on total-variation distance, rather than enforcing a prescribed constraint~\citep{li2026annealed}.
Recently, Cactus constrains a proposal-specific auxiliary distribution within a KL budget~\citep{hao2026cactus}.
Because this distribution depends on the sampled proposal, its parameter $\delta$ does not directly impose the same KL bound on the overall emitted marginal.
We instead constrain the actual one-step output marginal and maximize its overlap with the draft distribution.
Lossless analyses characterize the acceptance frontier through optimal transport, block verification, and multi-draft formulations~\citep{sun2023spectr, sun2025block, khisti2024multi}.
We characterize the frontier under a prescribed distribution-shift budget.

\subsection{Draft Model Alignment via Distillation}
DistillSpec emphasizes draft-generated on-policy data and divergence choice~\citep{zhou2024distillspec}.
Online SD adapts drafters to observed user queries~\citep{liu2023online}.
Sequence-level KD uses teacher-generated outputs~\citep{kim2016sequence}.
GKD and MiniLLM train on student-generated sequences to reduce train--inference mismatch, paralleling DAgger and scheduled sampling~\citep{agarwal2024policy, gu2023minillm, pmlr-v15-ross11a, bengio2015scheduled}.
Unlike student-generated on-policy distillation, our target-trajectory distillation trains the drafter with teacher forcing on trajectories generated by the frozen target under the inference-time sampling configuration.

\section{Optimality of the KL-Constrained Projection}
\label{app:final-kl-optimality}

Let $P,Q\in\mathcal S_{\mathcal V}$ be the post-filtering target and draft
distributions for a given decoding history. Under the
configuration used in our experiments, which applies a positive numerical
probability floor of $10^{-30}$ before final softmax renormalization, we assume
$P_v,Q_v>0$ for every $v$. The theorem below is
stated for this full-support setting. Let $R$ be the actual one-step output
marginal after acceptance and rejection recovery. For a given $R$, the largest
accepted mass is
\begin{equation}
\label{eq:app-overlap-objective}
\mathcal A(R,Q)=\sum_v\min(R_v,Q_v),
\end{equation}
attained by accepting proposal $v$ with probability
$\min(1,R_v/Q_v)$. Define the rejection probability
\begin{equation}
\label{eq:app-rejection-probability}
\begin{aligned}
\rho
&=1-\sum_v\min(R_v,Q_v) \\
&=\sum_v(R_v-Q_v)_+.
\end{aligned}
\end{equation}
If $\rho>0$, rejection is followed by
\begin{equation}
\label{eq:app-residual}
G_v=\frac{(R_v-Q_v)_+}{\rho}.
\end{equation}
Then the emitted mass of token $v$ is
$\min(R_v,Q_v)+\rho G_v=R_v$. If $\rho=0$, then $R=Q$ and all
proposals are accepted. Thus, the KL constraint below is imposed on
the actual output distribution:
\begin{equation}
\label{eq:app-primal}
\begin{aligned}
\max_{R\in\mathcal S_{\mathcal V}}\quad
&\sum_v\min(R_v,Q_v) \\
\text{s.t.}\quad
&D_{\mathrm{KL}}(R\Vert P)\le\Delta.
\end{aligned}
\end{equation}

\paragraph{Theorem.}
In the setting stated above: (i) if $\Delta=0$, the
optimizer is $R^\star=P$; (ii) if $D_{\mathrm{KL}}(Q\Vert P)\le\Delta$,
the optimizer is $R^\star=Q$; and (iii) if
$0<\Delta<D_{\mathrm{KL}}(Q\Vert P)$, there exist
$0<\ell<1<u$ such that
\begin{equation}
\label{eq:app-clipping-theorem}
R_v^\star=\operatorname{clip}(Q_v,\ell P_v,uP_v).
\end{equation}

\paragraph{Proof.}
For case (i), nonnegativity of KL and
$D_{\mathrm{KL}}(R\Vert P)=0$ if and only if $R=P$ show that $P$ is the only
feasible distribution when $\Delta=0$. For case (ii),
$\mathcal A(R,Q)=1-D_{\mathrm{TV}}(R,Q)\le 1$, with equality if and only if
$R=Q$; hence a feasible $Q$ is the unique optimizer.
Consider the nontrivial case (iii), where
$0<\Delta<D_{\mathrm{KL}}(Q\Vert P)$. The KL constraint is active at the
optimum: if it were slack, moving a sufficiently small distance from $R^\star$
toward $Q$ would remain feasible and strictly increase
Eq.~\eqref{eq:app-overlap-objective}. 
Moreover, $R_v^\star>0$ for every $v$.
Indeed, if $R_i^\star=0<Q_i$, normalization implies the existence of
$j$ with $R_j^\star>Q_j$; moving an infinitesimal mass from $j$ to $i$
increases the overlap, while the directional derivative of
$R_i\log(R_i/P_i)$ at zero is $-\infty$, so the KL divergence also decreases.

Minimize the negative overlap and introduce multipliers $\eta\ge0$ and
$\nu\in\mathbb R$:
\begin{equation}
\begin{aligned}
\mathcal L(R,\eta,\nu)
={}&-\sum_v\min(R_v,Q_v) \\
&+\eta\!\left(D_{\mathrm{KL}}(R\Vert P)-\Delta\right) \\
&+\nu\!\left(\sum_vR_v-1\right).
\end{aligned}
\end{equation}
The problem is convex and satisfies Slater's condition. In the nontrivial case,
normalization implies coordinates both below and above $Q$, which rules out
$\eta=0$; hence $\eta>0$. Let
\begin{equation}
h_v\in\partial[-\min(R_v,Q_v)]
=
\begin{cases}
-1, & R_v<Q_v,\\
[-1,0], & R_v=Q_v,\\
0, & R_v>Q_v.
\end{cases}
\end{equation}
KKT stationarity gives
\begin{equation}
0\in h_v+\eta\left(\log\frac{R_v}{P_v}+1\right)+\nu.
\end{equation}
Define
\begin{equation}
\label{eq:app-threshold-definitions}
\begin{aligned}
\ell&=\exp\!\left(-1-\frac{\nu}{\eta}\right), \\
u&=\exp\!\left(-1-\frac{\nu}{\eta}+\frac{1}{\eta}\right).
\end{aligned}
\end{equation}
Here $u>\ell$, and stationarity yields
\begin{equation}
R_v^\star=
\begin{cases}
uP_v,&R_v^\star<Q_v,\\
Q_v,&R_v^\star=Q_v,\\
\ell P_v,&R_v^\star>Q_v,
\end{cases}
\end{equation}
with the corresponding conditions $Q_v>uP_v$,
$\ell P_v\le Q_v\le uP_v$, and $Q_v<\ell P_v$. This is exactly
Eq.~\eqref{eq:app-clipping-theorem}. Thus every optimizer has the stated
clipping form. Normalization implies $\ell\le1\le u$. Since the KL constraint
is active and $\Delta>0$, we have $R^\star\ne P$; if either $u=1$ or $\ell=1$,
normalization would instead force $R^\star=P$. Hence, $\ell<1<u$.
\hfill$\square$

For completeness, in the nontrivial regime of case (iii), define
\begin{equation}
\label{eq:app-active-sets}
\begin{aligned}
\mathcal U&=\{v:Q_v>uP_v\}, \\
\mathcal L&=\{v:Q_v<\ell P_v\}, \\
\mathcal M&=\mathcal V\setminus(\mathcal U\cup\mathcal L).
\end{aligned}
\end{equation}
and
\begin{equation}
\label{eq:app-active-statistics}
\begin{aligned}
A   &= \sum_{\mathcal U} P_v,
&\,
B   &= \sum_{\mathcal L} P_v, \\
q_M &= \sum_{\mathcal M} Q_v,
&\,
K_M &= \sum_{\mathcal M} Q_v \log\frac{Q_v}{P_v}.
\end{aligned}
\end{equation}
In this regime, the exact thresholds satisfy
\begin{equation}
\label{eq:app-threshold-equations}
\begin{aligned}
uA+\ell B+q_M&=1, \\
uA\log u+\ell B\log\ell+K_M&=\Delta.
\end{aligned}
\end{equation}
The active sets depend on $(\ell,u)$, which motivates the bounded-pass numerical
approximation in Appendix~\ref{app:final-kl-solver}. The result establishes per-step acceptance optimality under the KL constraint.

\section{Bounded-Pass Threshold Approximation}
\label{app:final-kl-solver}

Exact thresholds require resolving active sets that depend on $(\ell,u)$. We avoid sorting the whole vocabulary by using a second-order initialization followed by three Newton and three settling updates.
The following description corresponds to the default threshold update.
Define
\begin{equation}
\begin{aligned}
\mathcal U_0&=\{v:Q_v>P_v\}, \\
\mathcal L_0&=\{v:Q_v<P_v\}.
\end{aligned}
\end{equation}
with $A_0=\sum_{v\in\mathcal U_0}P_v$ and
$B_0=\sum_{v\in\mathcal L_0}P_v$. If either initial direction is numerically
negligible under the implementation tolerance, the row is recorded as a
numerically degenerate plateau status and uses $R=P$. This numerical status does
not imply that $R=P$ is the exact mathematical optimum when the corresponding
mass is small but nonzero. Otherwise, the second-order initialization is
\begin{equation}
\label{eq:second-order-init}
\begin{aligned}
u_0
&=1+\sqrt{\frac{2\Delta B_0}{A_0(A_0+B_0)}}, \\
\ell_0
&=\max\!\left\{
1-\sqrt{\frac{2\Delta A_0}{B_0(A_0+B_0)}},
\epsilon_{\ell}
\right\}.
\end{aligned}
\end{equation}
We use
$\epsilon_{\mathrm m}=\epsilon_{\ell}=\epsilon_{\mathrm d}=10^{-7}$ in the
implementation, where $\epsilon_{\mathrm m}$ guards active-set
probability masses. The projection-validation tolerance is
$\epsilon_{\mathrm{val}}=5\times10^{-5}$.

For each refinement, recompute the active sets and statistics in
Eqs.~\eqref{eq:app-active-sets} and~\eqref{eq:app-active-statistics}.
Normalization at the current $u$ first produces a temporary lower threshold
\begin{equation}
\label{eq:temporary-lower}
\ell_{\mathrm{tmp}}
=\operatorname{clip}\!\left(\frac{1-q_M-Au}{B},\epsilon_{\ell},1\right).
\end{equation}
This value is used only to evaluate the current KL residual and Newton direction,
\begin{equation}
\label{eq:newton-evaluation}
\begin{aligned}
K(u)
&=Au\log u
  +B\ell_{\mathrm{tmp}}\log\ell_{\mathrm{tmp}}+K_M, \\
d(u)
&=A\log\frac{u}{\ell_{\mathrm{tmp}}}.
\end{aligned}
\end{equation}
When the unclipped normalization value $(1-q_M-Au)/B$ lies strictly inside
$(\epsilon_{\ell},1)$, $K(u)$ is the exact KL for the current active sets and
$d(u)$ is its derivative. At a clipping boundary, we use $K(u)-\Delta$ and $d(u)$ as a
safeguarded KL residual and Newton direction, respectively.
If $A$ or $B$ is numerically degenerate, if $K(u)$ or $d(u)$ is non-finite, or
if $d(u)\le\epsilon_{\mathrm d}$, the refinement is skipped and the previous
$(\ell,u)$ is retained. Any invalid value arising after the safeguarded update
is rejected during final projection validation.

Otherwise, constrain the undamped Newton candidate to
\begin{equation}
\label{eq:newton-clamp}
\begin{aligned}
1&\le\widehat u\le u_{\max}, \\
u_{\max}&=\max\!\left(\frac{1-q_M-B\epsilon_{\ell}}{A},1\right),
\end{aligned}
\end{equation}
where the upper bound reserves positive lower-clipped mass. Explicitly,
\begin{equation}
\label{eq:newton-update}
\widehat u
=\operatorname{clip}\!\left(
 u-\frac{K(u)-\Delta}{d(u)},1,u_{\max}
\right).
\end{equation}
The corresponding undamped lower candidate is
\begin{equation}
\label{eq:newton-lower}
\widehat\ell
=\operatorname{clip}\!\left(
\frac{1-q_M-A\widehat u}{B},\epsilon_{\ell},1
\right).
\end{equation}
We use the full $\widehat u$ when $(\widehat\ell,\widehat u)$ preserves
active-set membership and otherwise set
$u_{\mathrm n}=0.75u+0.25\widehat u$. After damping, normalization is
recomputed at the committed upper threshold,
\begin{equation}
\ell_{\mathrm n}
=\operatorname{clip}\!\left(
\frac{1-q_M-Au_{\mathrm n}}{B},\epsilon_{\ell},1
\right),
\end{equation}
and the valid pair $(\ell_{\mathrm n},u_{\mathrm n})$ is committed together.

After the three Newton steps, $u$ is held constant and the lower threshold is
settled by repeatedly recomputing the active sets and applying
\begin{equation}
\label{eq:lower-settling}
\ell\leftarrow
\operatorname{clip}\!\left(\frac{1-q_M-uA}{B},\epsilon_{\ell},1\right)
\end{equation}
whenever $B>\epsilon_{\mathrm m}$. The main configuration uses three Newton and
three settling updates. Finally, we reconstruct $R$, validate finiteness,
normalization, support, and
$D_{\mathrm{KL}}(R\Vert P)\le\Delta+\epsilon_{\mathrm{val}}$, and use strict $R=P$
when validation fails. This numerical fallback is distinct from the
initialization-time degenerate status.

\paragraph{GPU Implementation.}
The vLLM path reuses filtered logits and precomputed blockwise softmax statistics, reconstructing the required log-probabilities in custom Triton kernels without materializing $R$.
It stores only thresholds, status flags, and diagnostics per verifier row.
For low-level implementation details, we refer readers to our released code.\textsuperscript{\ref{fn:code}}

\begin{algorithm}[t]
\caption{Bounded-pass KL-constrained output projection}
\label{alg:final-kl-projection}
\begin{algorithmic}[1]
\footnotesize
\REQUIRE Full-support distributions $P,Q$; budget $\Delta$
\ENSURE Projection status and thresholds $(\ell,u)$
\STATE $K_Q\leftarrow D_{\mathrm{KL}}(Q\Vert P)$
\IF{$K_Q\le\Delta$}
    \STATE \textbf{return} \textsc{AllAccept} $(R=Q)$
\ENDIF
\STATE Compute $(A_0,B_0)$ from $(\mathcal U_0,\mathcal L_0)$
\IF{$\min(A_0,B_0)\le\epsilon_{\mathrm m}$}
    \STATE \textbf{return} \textsc{NumPlateau} $(R=P)$
\ENDIF
\STATE Initialize $(\ell,u)$ using Eq.~\eqref{eq:second-order-init}
\FOR{$t=1$ \TO $3$}
    \STATE Compute active-set statistics $(A,B,q_M,K_M)$
    \IF{$\min(A,B)\le\epsilon_{\mathrm m}$}
        \STATE \textbf{continue}
    \ENDIF
    \STATE Evaluate $(\ell_{\mathrm{tmp}},K,d)$ using
           Eqs.~\eqref{eq:temporary-lower}--\eqref{eq:newton-evaluation}
    \IF{$\neg\operatorname{finite}(K,d)$ or $d\le\epsilon_{\mathrm d}$}
        \STATE \textbf{continue}
    \ENDIF
    \STATE Compute $(\widehat\ell,\widehat u)$ using
           Eqs.~\eqref{eq:newton-clamp}--\eqref{eq:newton-lower}
    \STATE Dampen $\widehat u$ only if active-set membership changes
    \STATE Renormalize $\ell$ and commit $(\ell,u)$
\ENDFOR
\FOR{$t=1$ \TO $3$}
    \STATE Recompute active-set statistics $(A,B,q_M)$
    \IF{$B>\epsilon_{\mathrm m}$}
        \STATE Update $\ell$ using Eq.~\eqref{eq:lower-settling}
    \ENDIF
\ENDFOR
\STATE $R_v\leftarrow\operatorname{clip}(Q_v,\ell P_v,uP_v)$
\IF{$R$ fails normalization, finiteness, or KL validation}
    \STATE \textbf{return} \textsc{Strict} $(R=P)$
\ENDIF
\STATE \textbf{return} \textsc{Relaxed} $(\ell,u)$
\end{algorithmic}
\end{algorithm}

\section{Experimental Details}
\label{app:evaluation}

For generation, we use draft length $\gamma=3$, top-$p=0.8$, top-$k=25$,
and repetition-aware sampling
(RAS)~\cite{chen2024vall}.
We analytically marginalize the RAS retry step: if a token sampled from the top-$p$/top-$k$-filtered distribution meets the repetition criterion, it is replaced by a sample from the untruncated distribution with that token excluded.
We use the resulting marginal distributions for speculative verification instead of explicitly resampling.

For drafter training, we use the train splits of
LibriTTS~\cite{zen2019libritts}, a 24 kHz English audiobook corpus comprising approximately 585 hours of speech from 2,456 speakers. 
The CE and KD drafters use ground-truth LibriTTS speech tokens.
For target-trajectory distillation, the frozen target model generates a speech-token sequence for each text prompt from the same splits, conditioned on the text and a fixed instruction without reference audio.
Generation uses the same top-$p$, top-$k$, and RAS settings as inference.
We exclude termination tokens and retain the generated speech-token sequences for distillation.

Each drafter is trained for 50,000 steps with a batch size of 16 on a single NVIDIA V100 16GB GPU. 
We use a learning rate of $5\times10^{-4}$, 500 warmup steps, and an exponential learning-rate scheduler. 
Target trajectories are generated on a single NVIDIA RTX 4090 24GB GPU, which is also used for all inference measurements.

We evaluate on two English zero-shot TTS benchmarks: Seed-TTS-eval
test-en~\cite{anastassiou2024seed} with 1,088 examples and 3--20-second reference utterances, and the LibriSpeech-PC test-clean subset~\cite{chen2025f5,meister2023librispeech} with 1,127 examples and 4--10-second target utterances totaling approximately two hours.

We compute WER using faster-whisper\footnote{\url{https://github.com/SYSTRAN/faster-whisper}} with Whisper-large-v3~\cite{radford2023robust}. We follow the
Seed-TTS protocol~\cite{anastassiou2024seed} for Seed-TTS-eval and the F5-TTS
protocol~\cite{chen2025f5} for LibriSpeech-PC. SIM is the cosine similarity
between embeddings of generated and prompt speech extracted with a
WavLM-Large-based ECAPA-TDNN model~\cite{chen2022wavlm}. We estimate speech
naturalness with UTMOS, a neural mean opinion score (MOS)
predictor~\cite{saeki2022utmos}.

\begin{table}[t]
    \definecolor{rapidbg}{HTML}{D9F0EC}
    \centering
    \footnotesize
    \setlength{\tabcolsep}{1pt}
    \begin{tabular}{lccc}
        \toprule
        \textbf{Method} & \textbf{LLM-only}$\downarrow$ & \textbf{Stream}$\downarrow$ & \textbf{Non-stream}$\downarrow$ \\
        \midrule
        CosyVoice3 (Target)                     & 0.052 & 0.125 & 0.126 \\
        \midrule
        CE Drafter                              & 0.040 & 0.109 & 0.111 \\
        \quad + SSD ($\beta=0.12$)              & 0.036 & 0.108 & 0.110 \\
        \quad + Cactus ($\delta=0.05$)          & 0.033 & 0.106 & 0.107 \\
        \rowcolor{rapidbg}\quad + RAPID ($\Delta=0.4$)            & 0.033 & 0.106 & 0.108 \\
        \midrule
        KD Drafter                              & 0.037 & 0.108 & 0.110 \\
        \quad + SSD ($\beta=0.12$)              & 0.034 & 0.103 & 0.105 \\
        \quad + Cactus ($\delta=0.05$)          & 0.030 & 0.102 & 0.104 \\
        \rowcolor{rapidbg}\quad + RAPID ($\Delta=0.4$)            & 0.030 & 0.102 & 0.104 \\
        \midrule
        Target Traj. Drafter                 & 0.036 & 0.105 & 0.107 \\
        \quad + SSD ($\beta=0.12$)              & 0.032 & 0.101 & 0.102 \\
        \quad + Cactus ($\delta=0.05$)          & 0.028 & 0.100 & 0.102 \\
        \rowcolor{rapidbg}\quad + RAPID ($\Delta=0.4$)            & 0.028 & 0.100 & 0.102 \\
        \bottomrule
    \end{tabular}
    \caption{RTF for the Seed-TTS-eval runs in
    Table~\ref{tab:seedtts_results}. Stream and Non-stream report end-to-end
    RTF. All measurements use a single
    NVIDIA RTX 4090 24GB GPU. Model initialization, warm-up, input WAV loading,
    and output writes are excluded.}
    \label{tab:seedtts_rtf}
\end{table}

\begin{figure}[!t]
    \centering
    \includegraphics[width=1.0\linewidth]{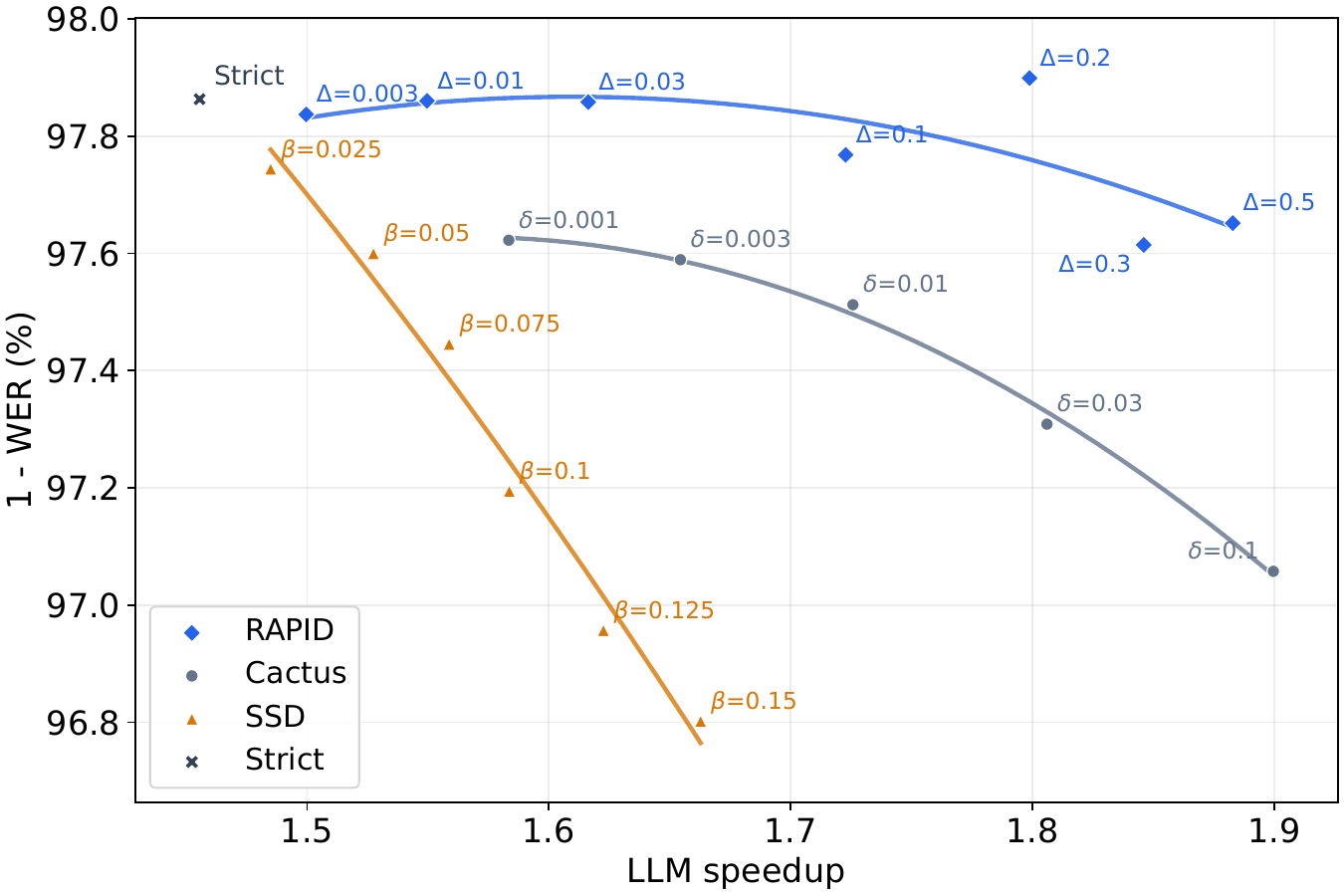}
    \caption{Trade-offs between WER and LLM-stage speedup relative to target-only decoding.
    Higher and farther right is better.}
    \label{fig:analysis-speedup}
\end{figure}
\begin{table}[t]
    \centering
    \setlength{\tabcolsep}{4pt}
    \resizebox{\columnwidth}{!}{%
    \begin{tabular}{lcccc}
        \toprule
        \textbf{Drafter} & \textbf{Speedup} $\uparrow$ & \textbf{WER} $\downarrow$ & \textbf{SIM} $\uparrow$ & \textbf{UTMOS} $\uparrow$ \\
        \midrule
        CE               & +25.17\% & +0.738 & -0.010 & -0.000 \\
        KD               & +19.15\% & +0.861 & -0.007 & -0.001 \\
        Target Traj.     & +27.11\% & +0.373 & -0.011 & +0.015 \\
        \bottomrule
    \end{tabular}%
    }
    \caption{Drafter ablation of our final-output KL projection ($\Delta=0.4$) on Seed-TTS-eval. Each value is the change from strict speculative decoding with the same drafter.}
    \label{tab:drafter_ablation}
\end{table}

\begin{table}[t]
    \definecolor{rapidbg}{HTML}{D9F0EC}
    \centering
    \renewcommand{\arraystretch}{1.05}
    \setlength{\tabcolsep}{8pt}
    \newcommand{\meanci}[2]{\ensuremath{#1}\,{\footnotesize$\pm$#2}}
    \resizebox{\linewidth}{!}{%
        \begin{tabular}{lrr}
            \toprule
            \textbf{Method}          & \textbf{CMOS} $\uparrow$ & \textbf{SMOS} $\uparrow$ \\
            \midrule
            CosyVoice3 (Target)      & \meanci{-0.217}{0.152}   & \meanci{4.200}{0.138}    \\
            \midrule
            Strict SD               & \meanci{-0.046}{0.163}   & \meanci{4.208}{0.136}    \\
            Cactus                  & \meanci{-0.246}{0.169}   & \meanci{4.183}{0.130}    \\
            \rowcolor{rapidbg}RAPID & \meanci{-0.267}{0.176}   & \meanci{4.296}{0.125}    \\
            \bottomrule
        \end{tabular}%
    }
    \caption{Human evaluation on Seed-TTS-eval (mean $\pm$ 95\% CI).
    CMOS measures naturalness relative to ground-truth speech, and SMOS measures speaker similarity.
    All SD methods use the Target Traj. Drafter.}
    \label{tab:mos_results}
\end{table}

Target-relative speedup is the target-only run's total vLLM generation time
divided by that of each evaluated method. Accepted Tok. is the mean number of
output tokens emitted per speculative decoding step, equal to one plus the mean
number of accepted draft tokens. For each evaluation example, all methods use
the same prompt, sampling seed, and top-$p$/top-$k$/RAS configuration. We do
not report PCG speedup because its runtime implementation is not optimized.

\section{Additional Analysis}\label{app:additional_analysis}

\subsection{Runtime and Quality Trade-offs}
\label{app:runtime-quality}

Figure~\ref{fig:analysis-speedup} compares WER against measured LLM-stage speedup for RAPID, Cactus, SSD, and strict SD.
Measured speedup reflects method-specific runtime overhead, resulting in small changes in the relative positions of the trade-off curves.
The overall trends remain consistent with the tokens-per-step analysis.
PCG is excluded because optimized latency measurements are unavailable.

Table~\ref{tab:seedtts_rtf} compares LLM-only and end-to-end real-time factors
(RTFs) across drafters and relaxation methods on Seed-TTS-eval. LLM-only RTF
is computed as the total vLLM time for speech-token generation divided by the
duration of the generated speech.
RAPID with the Target Traj. Drafter achieves the lowest LLM-only RTF of 0.028,
approximately 46\% below the target-only RTF of 0.052. Its streaming and
non-streaming end-to-end RTFs are 0.100 and 0.102, respectively, approximately
20\% and 19\% below the target-only values of 0.125 and 0.126.
Because RAPID and Cactus were configured for comparable speedups, their RTFs
are nearly identical across drafters, enabling quality comparison at matched
inference efficiency in Table~\ref{tab:seedtts_results}.

\begin{table}[!t]
    \definecolor{rapidbg}{HTML}{D9F0EC}
    \centering
    \renewcommand{\arraystretch}{1.05}
    \setlength{\tabcolsep}{4pt}
    \resizebox{\linewidth}{!}{%
        \begin{tabular}{lcccc}
            \toprule
            \textbf{Method}                              & \textbf{WER}$\downarrow$ & \textbf{SIM}$\uparrow$ & \textbf{UTMOS}$\uparrow$ & \textbf{Acc. Tok.}$\uparrow$ \\
            \midrule
            IndexTTS2 (Target)                           &                          2.27 &                  0.705 &                    3.632 &                            1.000 \\
            \midrule
            CE Drafter                                   &                          2.32 &                  0.705 &                    3.618 &                            1.202 \\
            \quad + SSD ($\beta=0.12$)                    &                          3.41 &                  0.712 &                    3.586 &                            1.381 \\
            \quad + PCG ($\theta=0.57$)                   &                          2.44 &                  0.708 &                    3.610 &                            1.423 \\
            \quad + Cactus ($\delta=0.05$)                &                          2.21 &                  0.707 &                    3.618 &                            1.289 \\
            \rowcolor{rapidbg}\quad + RAPID ($\Delta=0.4$) &                          2.32 &                  0.707 &                    3.607 &                            1.331 \\
            \midrule
            KD Drafter                                   &                          2.28 &                  0.705 &                    3.618 &                            1.457 \\
            \quad + SSD ($\beta=0.12$)                    &                          2.99 &                  0.709 &                    3.594 &                            1.659 \\
            \quad + PCG ($\theta=0.57$)                   &                          2.32 &                  0.706 &                    3.607 &                            1.733 \\
            \quad + Cactus ($\delta=0.05$)                &                          2.30 &                  0.705 &                    3.623 &                            1.645 \\
            \rowcolor{rapidbg}\quad + RAPID ($\Delta=0.4$) &                          2.33 &                  0.706 &                    3.615 &                            1.701 \\
            \midrule
            Target Traj. Drafter                         &                          2.27 &                  0.703 &                    3.619 &                            1.600 \\
            \quad + SSD ($\beta=0.12$)                    &                          2.45 &                  0.705 &                    3.607 &                            1.819 \\
            \quad + PCG ($\theta=0.57$)                   &                          2.48 &                  0.706 &                    3.618 &                            1.889 \\
            \quad + Cactus ($\delta=0.05$)                &                          2.35 &                  0.706 &                    3.621 &                            1.865 \\
            \rowcolor{rapidbg}\quad + RAPID ($\Delta=0.4$) &                          2.27 &                  0.707 &                    3.617 &                            1.936 \\
            \bottomrule
        \end{tabular}%
    }
    \caption{Results with IndexTTS2 on 1,088 Seed-TTS-eval utterances.
    WER follows the Seed-TTS evaluation protocol.
    We use the CosyVoice3 relaxation settings, adjusting only PCG for differences in model embeddings.
    Acc. Tok. denotes accepted tokens.}
    \label{tab:indextts_results}
\end{table}

We measured average generation time per decoding step on an NVIDIA RTX 4090 with $\gamma=3$, dividing each method's total generation time by its number of decoding steps.
Relative to strict SD, RAPID increases this average by 31.6~$\mu$s, compared with 1.8~$\mu$s for Cactus and 1.6~$\mu$s for SSD.
The 31.6~$\mu$s increase corresponds to 1.03\% of strict SD's average generation time per decoding step, including drafting and prefill.
This indicates that RAPID introduces limited additional latency relative to the full decoding-step cost.
These measurements do not isolate projection-kernel overhead.

\subsection{Relaxation Efficiency across Drafters}
\label{app:drafter-efficiency}

Table~\ref{tab:drafter_ablation} reports the changes in inference speed and
quality when RAPID ($\Delta=0.4$) is applied to each drafter, relative to strict
speculative decoding.
RAPID with the Target Traj. Drafter achieves the largest speedup gain of
27.11\% while limiting the WER increase to 0.373, approximately half that
observed with the CE and KD Drafters.
These results suggest that target-trajectory distillation improves RAPID's
relaxation efficiency while limiting WER degradation.

\subsection{Human Evaluation}
\label{app:human-evaluation}

Table~\ref{tab:mos_results} reports CMOS and SMOS results on Seed-TTS-eval.
We recruited 30 unpaid volunteers from a university.
Each participant evaluated 20 randomly selected utterances per metric.
RAPID achieves a CMOS comparable to that of Cactus and the highest SMOS among all evaluated methods.

\subsection{Additional Target Model}
\label{app:additional-target}

Table~\ref{tab:indextts_results} reports WER, SIM, UTMOS, and tokens per step for IndexTTS2 on Seed-TTS-eval across all three drafter-training schemes.
The results with the Target Traj. Drafter follow a similar trend to those for CosyVoice3.
RAPID achieves lower WER and more tokens per step than SSD, PCG, and Cactus.

\FloatBarrier
\subsection{Solver Accuracy and Fallback}
\label{app:solver-diagnostics}

We evaluated the bounded-pass solver described in Appendix~\ref{app:final-kl-solver} against a reference solution on Seed-TTS-eval at $\Delta=0.4$.
With three Newton and three settling updates, the solver retains 96.8\% of the reference mean overlap, with a mean gap of 2.50 percentage points.
Strict SD is used at 8.87\% of evaluated draft positions.
Projection-validation failures and numerically degenerate plateaus account for 6.04\% and 2.83\% of all evaluated positions, respectively.
RAPID therefore retains relaxed verification at 91.13\% of evaluated positions.
These rates are computed over all evaluated draft positions, including those discarded after an earlier rejection.

\end{document}